\documentclass[11pt]{article}

\usepackage[margin=1in]{geometry}
\usepackage{authblk}
\usepackage{amsmath,amssymb,amsthm,mathtools}
\usepackage{graphicx}
\usepackage{booktabs}
\usepackage{array}
\usepackage{enumitem}
\usepackage{hyperref}
\usepackage[nameinlink,capitalize]{cleveref}

\usepackage{tikz}
\usetikzlibrary{arrows.meta,positioning}

\newtheorem{theorem}{Theorem}[section]
\newtheorem{proposition}[theorem]{Proposition}
\newtheorem{lemma}[theorem]{Lemma}

\theoremstyle{definition}
\newtheorem{definition}[theorem]{Definition}
\newtheorem{example}[theorem]{Example}
\theoremstyle{remark}
\newtheorem{remark}[theorem]{Remark}

\newtheorem{assumption}{Assumption}[section]

\title{Generalized Mass-Action Rescue of Infinitesimal Homeostasis}

\date{}

\begin{document}

\author[1]{Deepraj Choudhary}
\author[2]{Abhishek Deshpande}
\author[3]{Jiaxin Jin}
\affil[1,2]{\small Center for Computational Natural Sciences and Bioinformatics, International Institute of Information Technology, Hyderabad} 
\affil[3]{\small Department of Mathematics, University of Louisiana at Lafayette}

\maketitle

\begin{abstract}

We study whether generalized mass-action kinetics can produce infinitesimal homeostasis in reaction networks that fail under classical mass-action kinetics. We focus on two-species binary reaction networks that are weakly reversible and deficiency zero, with a distinguished inflow rate constant serving as the input parameter. Among the $88$ networks in this class, $63$ cannot exhibit infinitesimal homeostasis under classical mass-action kinetics. We show that all $63$ failures admit generalized mass-action system (GMAS) rescue with kinetic deficiency zero. Moreover, we obtain graphical characterizations of GMAS rescue: for three-complex networks, the reactions entering the output complex determine whether perfect or nontrivial infinitesimal homeostasis can occur, whereas for four-complex networks, homeostasis occurs precisely when a kinetic reaction vector is parallel to the output axis and is necessarily perfect.
\end{abstract}

\section{Introduction}
\label{sec:introduction}

Homeostasis refers to a system's ability to maintain an output despite variations in an external input. It appears in many biological and biochemical settings, including metabolic regulation \cite{WatsonYilmazWalhout2015}, gene regulatory networks \cite{GRN}, and cellular signaling pathways \cite{GomesBlenis2015}. One mathematical framework for studying homeostasis uses input-output systems. In this framework, \emph{infinitesimal homeostasis} occurs when the derivative of the input-output function vanishes at a non-degenerate steady state \cite{duncan2024homeostasis, GolubitskyStewart2017, WangEtAl2021}. A special case is \emph{perfect homeostasis}, where the output is independent of the input on an interval, while \emph{nontrivial infinitesimal homeostasis} occurs when the output is not locally constant.

Biochemical reaction networks with a designated input provide a natural setting for studying infinitesimal homeostasis. Recent work has investigated infinitesimal homeostasis in reaction networks using graph-theoretic and algebraic approaches, including connections with injectivity and steady-state sensitivity \cite{CraciunDeshpande2022, JinRempala2026}. Under classical mass-action kinetics, the source complexes determine the exponents in the reaction rates, imposing restrictions on the steady-state responses to an input parameter. For certain networks, these restrictions preclude infinitesimal homeostasis. It is therefore natural to ask whether the failure of infinitesimal homeostasis is intrinsic to the reaction network or results from the restrictions of classical mass-action kinetics.

To distinguish between the two possibilities, we consider generalized mass-action kinetics. In a generalized mass-action system, the network remains unchanged, but the exponents in reaction rates are determined by assigned kinetic complexes that may differ from the source complexes \cite{CraciunMullerPanteaYu2019, JohnstonMullerPantea2019, MullerRegensburger2012}. This additional flexibility allows us to ask whether modifying the kinetic orders can produce infinitesimal homeostasis in a reaction network that fails under classical mass-action kinetics. We call this phenomenon \emph{generalized mass-action system (GMAS) rescue}, defined as follows.

\begin{definition}[GMAS rescue]
\label{def:gmas-rescue}

Let $G$ be a reaction network with an input and an output species. We say that $G$ admits a \emph{GMAS rescue} if $G$ cannot exhibit infinitesimal homeostasis under classical mass-action kinetics, but there exists a generalized mass-action system on $G$ that exhibits infinitesimal homeostasis. We call the rescue \emph{perfect} or \emph{nontrivial} if the resulting generalized mass-action system exhibits perfect or nontrivial infinitesimal homeostasis.
\end{definition}

In this work, we study GMAS rescue for two-species ($A$ and $B$) binary reaction networks that are weakly reversible and have deficiency zero. We assume that each network contains a distinguished inflow reaction $0\to A$ or $0\to2A$, whose rate constant $I>0$ serves as the input parameter, and take the steady-state concentration of species $B$ as the output. Weak reversibility and deficiency zero guarantee the existence of complex-balanced steady states under classical mass-action kinetics \cite{Feinberg1987, HornJackson1972}. For generalized mass-action systems, we consider kinetic-order graphs with kinetic deficiency zero. These assumptions allow us to analyze the dependence of positive steady states on the input through complex-balanced conditions.

We first classify infinitesimal homeostasis under classical mass-action kinetics for all $88$ networks in this class, consisting of $78$ three-complex and $10$ four-complex networks. We show that $25$ networks can exhibit infinitesimal homeostasis ($20$ perfect and five nontrivial), while the remaining $63$ cannot for any choice of positive reaction rate constants.

Our main results show that \emph{all $63$ classical failures admit GMAS rescue} and provide \emph{graphical characterizations of these rescues}. The rescues are possible for any choice of positive rate constants, although the required kinetic orders may depend on those constants. For three-complex networks, the presence or absence of the two reactions entering the output complex determines whether perfect or nontrivial infinitesimal homeostasis can occur. For four-complex networks, infinitesimal homeostasis occurs precisely when the kinetic reaction vector associated with the second reversible pair is parallel to the $B$-axis, in which case the homeostasis is necessarily perfect.

Finally, we apply our results to three examples motivated by reaction networks in pharmacokinetics and biochemical regulation. These examples show how generalized kinetic orders can produce perfect or nontrivial infinitesimal homeostasis in networks that fail under classical mass-action kinetics.

\paragraph{Structure of the paper.}
In \cref{sec:preliminaries}, we review the background and preliminaries on reaction networks, classical and generalized mass-action kinetics, and infinitesimal homeostasis. \cref{sec:classical} classifies the occurrence of infinitesimal homeostasis under classical mass-action kinetics for three- and four-complex networks. In \cref{sec:gmas-rescue}, we establish graphical characterizations of GMAS rescue for these networks. In \cref{sec:applications}, we illustrate our results through three applications motivated by pharmacokinetics and biochemical regulation. Finally, \cref{sec:discussion} summarizes the main conclusions and discusses directions for future research.

\paragraph{Notation.}
Throughout this paper, we consider reaction networks involving $n$ species $X_1,\ldots, X_n$. We write $\mathbb{R}_{>0}^n$ and $\mathbb{R}_{\geq0}^n$ for the positive and nonnegative orthants of $\mathbb{R}^n$, respectively.

\section{Background and preliminaries}
\label{sec:preliminaries}

In this section, we collect the definitions and results from reaction network theory and the theory of infinitesimal homeostasis that will be used throughout the paper.

\subsection{Reaction networks and mass-action systems}
\label{subsec:mas}

We begin by recalling some basic terminology from reaction network theory \cite{Feinberg1972, Feinberg1987, HornJackson1972, Horn1972, Sontag2001}.

\begin{definition}[\cite{Feinberg1987, HornJackson1972}]

A \emph{reaction network} $G=(V,E)$ is a directed graph with finite vertex set
$V\subseteq\mathbb{Z}_{\geq 0}^{n}$ and finite edge set $E\subseteq V\times V$,
with no self-loops or isolated vertices. Each vertex
$\boldsymbol{y}=(y_1,\ldots,y_n)^{\intercal}\in V$ is called a
\emph{complex} and represents the linear combination
$y_1X_1+\cdots+y_nX_n$. A directed edge
$\boldsymbol{y}\to\boldsymbol{y}^{\prime}\in E$ is called a
\emph{reaction}, where $\boldsymbol{y}$ and $\boldsymbol{y}^{\prime}$ are
the source and target complexes, respectively. The vector
$\boldsymbol{y}^{\prime}-\boldsymbol{y}\in\mathbb{R}^{n}$ is called the
corresponding \emph{reaction vector}.
\end{definition}

\begin{definition}[\cite{Feinberg1987}]

Let $G=(V, E)$ be a reaction network.

\begin{enumerate}
\item[(a)] The connected components of the reaction network $G$ are called the \emph{linkage classes} of $G$. We denote the number of
linkage classes by $\ell$.

\item[(b)] A linkage class is called \emph{weakly reversible} if every
reaction in the linkage class belongs to a directed cycle. The network
$G$ is \emph{weakly reversible} if every linkage class is weakly reversible.
\end{enumerate}
\end{definition}

\begin{definition}[\cite{Feinberg1987, HornJackson1972}]

The \emph{stoichiometric subspace} of a reaction network $G=(V,E)$ is
\[
\mathcal{S}_{G}
=
\operatorname{span}
\left\{
\boldsymbol{y}'-\boldsymbol{y}
\mid
\boldsymbol{y}\to\boldsymbol{y}'\in E
\right\}.
\]
We denote $s=\dim (\mathcal{S}_{G})$. For an initial condition
$\boldsymbol{x}_{0}\in\mathbb{R}_{>0}^{n}$, the corresponding
\emph{stoichiometric compatibility class} is
$(\boldsymbol{x}_{0}+\mathcal{S}_{G})\cap\mathbb{R}_{>0}^{n}$.
\end{definition}

\begin{definition}[\cite{Feinberg1987}]

Let $G=(V,E)$ be a reaction network with $\ell$ linkage classes and
$\dim\mathcal{S}_{G}=s$. The \emph{deficiency} of $G$ is
\[
\delta_G=|V|-\ell-s.
\]
The deficiency $\delta_G$ is always a non-negative integer
\cite{Feinberg1987}. Moreover, $\delta_G=0$ if and only if the complexes
within each linkage class are affinely independent and the stoichiometric
subspaces associated with the linkage classes form a direct sum.
\end{definition}

We next define the mass-action system associated with a reaction network.

\begin{definition}[\cite{Feinberg1987, HornJackson1972, Sontag2001}]

Let $G=(V, E)$ be a reaction network. For each reaction
$\boldsymbol{y}\to\boldsymbol{y}'\in E$, let
$k_{\boldsymbol{y}\to\boldsymbol{y}'}>0$ denote its reaction rate constant,
and let
$\boldsymbol{k}=(k_{\boldsymbol{y}\to\boldsymbol{y}'})_
{\boldsymbol{y}\to\boldsymbol{y}'\in E}\in\mathbb{R}_{>0}^{|E|}$.
The \emph{mass-action system} generated by $(G,\boldsymbol{k})$ is
\begin{equation}
\frac{d\boldsymbol{x}}{dt}
=
\sum_{\boldsymbol{y}\to\boldsymbol{y}'\in E}
k_{\boldsymbol{y}\to\boldsymbol{y}'}
\boldsymbol{x}^{\boldsymbol{y}}
(\boldsymbol{y}'-\boldsymbol{y}),
\label{eq:mass_action_system}
\end{equation}
where $\boldsymbol{x}=(x_1,\ldots,x_n)^{\intercal}\in\mathbb{R}_{>0}^{n}$,
$\boldsymbol{y}=(y_1,\ldots,y_n)^{\intercal}\in V$, and we denote
$\boldsymbol{x}^{\boldsymbol{y}} = \prod_{i=1}^{n}x_i^{y_i}$.
The vector field on the right-hand side of
\eqref{eq:mass_action_system} belongs to $\mathcal{S}_{G}$. In addition,
the positive orthant is forward invariant under mass-action kinetics
\cite{Sontag2001}. Consequently, every trajectory with positive initial
condition $\boldsymbol{x}_0$ remains in
$(\boldsymbol{x}_0+\mathcal{S}_{G})\cap\mathbb{R}_{>0}^{n}$.
\end{definition}

\begin{definition}[\cite{Feinberg1972, HornJackson1972, Horn1972}]

Let $(G,\boldsymbol{k})$ be a mass-action system. A point
$\boldsymbol{x}^{*}\in\mathbb{R}_{>0}^{n}$ is called a
\emph{positive steady state} if the right-hand side of
\eqref{eq:mass_action_system} vanishes at $\boldsymbol{x}^{*}$.
A positive steady state $\boldsymbol{x}^{*}$ is called
\emph{complex-balanced} if, for every complex
$\boldsymbol{y}_{0}\in V$,
\begin{equation}
\sum_{\boldsymbol{y}_{0}\to\boldsymbol{y}'\in E}
k_{\boldsymbol{y}_{0}\to\boldsymbol{y}'}
(\boldsymbol{x}^{*})^{\boldsymbol{y}_{0}}
=
\sum_{\boldsymbol{y}\to\boldsymbol{y}_{0}\in E}
k_{\boldsymbol{y}\to\boldsymbol{y}_{0}}
(\boldsymbol{x}^{*})^{\boldsymbol{y}}.
\label{eq:complex_balance}
\end{equation}
A mass-action system admitting a complex-balanced steady state is called
\emph{complex-balanced}.
\end{definition}

We now recall the classical \emph{Deficiency Zero Theorem}.

\begin{theorem}[Deficiency Zero Theorem {\cite{Feinberg1987, HornJackson1972}}]
\label{thm:deficiency_zero}

Let $G=(V, E)$ be a deficiency zero reaction network.

\begin{enumerate}
\item[(a)] If $G$ is weakly reversible, then for every choice of positive
reaction rate constants $\boldsymbol{k}$, the mass-action system
$(G,\boldsymbol{k})$ is complex-balanced.
Moreover, every positive stoichiometric compatibility class contains a unique positive steady state, which is locally asymptotically stable relative to its stoichiometric compatibility class.

\item[(b)] If $G$ is not weakly reversible, then $(G,\boldsymbol{k})$
admits no positive steady state for any choice of positive reaction rate
constants $\boldsymbol{k}$.
\end{enumerate}
\end{theorem}

\subsection{Generalized mass-action systems}
\label{subsec:gmas}

We next recall generalized mass-action systems \cite{CraciunMullerPanteaYu2019, JohnstonMullerPantea2019, MullerRegensburger2012}. In a generalized mass-action system, the reaction network $G=(V, E)$ is unchanged, while the exponents appearing in the reaction rates are allowed to differ from the stoichiometric coefficients of the source complexes.

\begin{definition}[\cite{CraciunMullerPanteaYu2019, JohnstonMullerPantea2019, MullerRegensburger2012}]
\label{def:kinetic_order}

Let $G=(V, E)$ be a reaction network. To each complex
$\boldsymbol{y}\in V$, we associate a \emph{kinetic complex}
$\widetilde{\boldsymbol{y}}\in\mathbb{R}_{\geq 0}^{n}$, with distinct
complexes having distinct kinetic complexes. We denote
\[
\widetilde V
=
\left\{
\widetilde{\boldsymbol{y}}\in\mathbb{R}_{\geq 0}^{n}
\mid
\boldsymbol{y}\in V
\right\}.
\]
The kinetic complexes induce a directed graph
$\widetilde G=(\widetilde V,\widetilde E)$, where
\[
\widetilde{\boldsymbol{y}}\to\widetilde{\boldsymbol{y}}'
\in\widetilde E
\quad\text{if and only if}\quad
\boldsymbol{y}\to\boldsymbol{y}'\in E.
\]
We call $\widetilde G$ the \emph{kinetic-order graph} \cite{CraciunMullerPanteaYu2019}. 
The graphs $G$ and $\widetilde G$ have the same directed-edge structure,
with the vertices of $G$ replaced by the corresponding kinetic complexes.
Thus, their linkage classes are in one-to-one correspondence, and $G$ is
weakly reversible if and only if $\widetilde G$ is weakly reversible.
\end{definition}

\begin{definition}[\cite{JohnstonMullerPantea2019, MullerRegensburger2012}]

Let $G=(V,E)$ and $\widetilde G=(\widetilde V,\widetilde E)$ be as above.
We denote the corresponding \emph{generalized mass-action system} by
$(G,\widetilde G,\boldsymbol{k})$, whose dynamics is given by
\begin{equation}
\frac{d\boldsymbol{x}}{dt}
= \sum_{\boldsymbol{y}\to\boldsymbol{y}'\in E}
k_{\boldsymbol{y}\to\boldsymbol{y}'}
\boldsymbol{x}^{\widetilde{\boldsymbol{y}}}
(\boldsymbol{y}'-\boldsymbol{y}).
\label{eq:generalized_mass_action_system}
\end{equation}
The reaction vector in \eqref{eq:generalized_mass_action_system} remains
$\boldsymbol{y}'-\boldsymbol{y}$, while the kinetic complex
$\widetilde{\boldsymbol{y}}$ determines the exponents in the reaction
rate. 
When \(\widetilde{\boldsymbol{y}}=\boldsymbol{y}\) for all \(\boldsymbol{y}\in V\), the system reduces to classical mass-action kinetics.
\end{definition}

Analogous to mass-action systems, generalized mass-action systems admit the notion of complex-balanced steady states.

\begin{definition}[\cite{JohnstonMullerPantea2019,MullerRegensburger2012}]

Let $(G,\widetilde G,\boldsymbol{k})$ be a generalized mass-action system. A positive steady state $\boldsymbol{x}^*\in\mathbb{R}_{>0}^n$ is \emph{complex-balanced} if, for every complex $\boldsymbol{y}_0\in V$,
\[
\sum_{\boldsymbol{y}_0\to\boldsymbol{y}'\in E} k_{\boldsymbol{y}_0\to\boldsymbol{y}'}(\boldsymbol{x}^*)^{\widetilde{\boldsymbol{y}}_0}
=
\sum_{\boldsymbol{y}\to\boldsymbol{y}_0\in E} k_{\boldsymbol{y}\to\boldsymbol{y}_0}(\boldsymbol{x}^*)^{\widetilde{\boldsymbol{y}}}.
\]
\end{definition}

\begin{definition}[\cite{MullerRegensburger2012}]
\label{def:kinetic_deficiency}

The \emph{kinetic-order subspace} of a generalized mass-action system is
\[
\widetilde{\mathcal{S}}_{G}
=
\operatorname{span}
\left\{
\widetilde{\boldsymbol{y}}'
-
\widetilde{\boldsymbol{y}}
\mid
\boldsymbol{y}\to\boldsymbol{y}'\in E
\right\}.
\]
We denote $\widetilde{s}=\dim\widetilde{\mathcal{S}}_{G}$. The
\emph{kinetic deficiency} is the deficiency of the kinetic-order graph
$\widetilde G$, namely
\[
\widetilde{\delta}_{G}
=
|\widetilde V|-\ell-\widetilde{s}
=
|V|-\ell-\widetilde{s}.
\]
Thus, a generalized mass-action system $(G,\widetilde G,\boldsymbol{k})$ carries two related but distinct structures. The original network $G$ determines the stoichiometric subspace $\mathcal{S}_{G}$ and deficiency $\delta_G$, whereas the kinetic-order graph $\widetilde G$ determines the kinetic-order subspace $\widetilde{\mathcal{S}}_{G}$ and kinetic deficiency
$\widetilde{\delta}_{G}$.
\end{definition}

We next recall the \emph{Kinetic Deficiency Zero Theorem} for generalized mass-action systems.

\begin{theorem}[Kinetic Deficiency Zero Theorem \cite{JohnstonMullerPantea2019, MullerRegensburger2012}]
\label{thm:kinetic_deficiency_zero}

Let $(G,\widetilde G,\boldsymbol{k})$ be a generalized mass-action system, where $G$ is weakly reversible and $\widetilde{\delta}_G=0$.

\begin{enumerate}
\item[(a)] For every choice of positive reaction rate constants $\boldsymbol{k}$, the system $(G,\widetilde G,\boldsymbol{k})$ admits a complex-balanced steady state. 

\item[(b)] If $\boldsymbol{x}^*$ is a complex-balanced steady state, then the set of complex-balanced steady states is
\[
\left\{
\boldsymbol{x}\in\mathbb{R}_{>0}^n
\mid
\log\boldsymbol{x}-\log\boldsymbol{x}^*
\in\widetilde{\mathcal S}_G^\perp
\right\}.
\]
Furthermore, if $\delta_G=0$, then every positive steady state is complex-balanced, so the above set is precisely the set of all positive steady states.

\item[(c)] In particular, if $\mathcal S_G=\mathbb{R}^n$ and $\delta_G=0$, then $\widetilde{\mathcal S}_G=\mathbb{R}^n$. Consequently, for every choice of positive reaction rate constants $\boldsymbol{k}$, the system admits a unique positive steady state, which depends smoothly on $\boldsymbol{k}$.
\end{enumerate}
\end{theorem}

\begin{remark} \label{rmk:parametrization}

The results in \cite{JohnstonMullerPantea2019, MullerRegensburger2012} apply more generally without assuming that $\mathcal S_G$ and $\widetilde{\mathcal S}_G$ are full-dimensional. In the general setting, uniqueness of complex-balanced steady states within stoichiometric compatibility classes is governed by sign-vector conditions relating $\mathcal S_G$ and $\widetilde{\mathcal S}_G$, while complex-balanced steady states admit explicit parametrizations in terms of the reaction rate constants and additional parameters associated with $\widetilde{\mathcal S}_G^\perp$.
Part~(c) of Theorem~\ref{thm:kinetic_deficiency_zero} is the full-dimensional case used here. Since $\delta_G=\widetilde{\delta}_G=0$ and $\mathcal S_G=\mathbb{R}^n$ imply $\widetilde{\mathcal S}_G=\mathbb{R}^n$, we have $\widetilde{\mathcal S}_G^\perp=\{0\}$. Hence, the parametrization in Part~(b) consists of a single positive steady state, and the explicit parametrization in \cite{JohnstonMullerPantea2019} reduces to a smooth parametrization in terms of the reaction rate constants.
\end{remark}

\subsection{Infinitesimal homeostasis}
\label{subsec:homeostasis}

Finally, we recall the input-output formulation of homeostasis
\cite{duncan2024homeostasis,GolubitskyStewart2017,WangEtAl2021}.
Consider a smooth system of differential equations
\begin{equation}
\frac{d\boldsymbol{x}}{dt}
= \boldsymbol{f}(\boldsymbol{x},I),
\label{eq:input_output_system}
\end{equation}
where $\boldsymbol{x}=(x_1,\ldots,x_n)^{\intercal}$,
$\boldsymbol{f}=(f_1,\ldots,f_n)^{\intercal}$, and $I$ is an input
parameter. 
Without loss of generality, we assume that $x_1$ is the
\emph{input node}, $x_n$ is the \emph{output node}, and that $I$ appears
only in $f_1$.

Suppose $\boldsymbol{x}^*$ is a non-degenerate steady state of \eqref{eq:input_output_system} at $I=I^*$, i.e., the corresponding
Jacobian matrix $D_{\boldsymbol{x}}\boldsymbol{f}(\boldsymbol{x}^*,I^*)$ is non-singular. The implicit function theorem ensures a smooth family of steady states $\boldsymbol{x}(I)$ for $I$ near $I^*$ with $\boldsymbol{x}(I^*)=\boldsymbol{x}^*$. 
We call $x_n=x_n(I)$ the \emph{input-output function}.

\begin{definition}[\cite{duncan2024homeostasis,GolubitskyStewart2017,WangEtAl2021}]

The system \eqref{eq:input_output_system} exhibits
\emph{infinitesimal homeostasis} at $I=I^*$ if the input-output function satisfies
\[
x_n'(I^*)=0.
\]
Moreover, it exhibits \emph{perfect homeostasis} if $x_n'(I)\equiv0$ on an interval.
We call infinitesimal homeostasis at $I=I^*$ \emph{nontrivial} if $x_n(I)$ is not constant on any neighborhood of $I^*$. Thus, nontrivial infinitesimal homeostasis excludes the case of perfect homeostasis.
\end{definition}

We now recall the homeostasis matrix and its relation to infinitesimal
homeostasis. Let $J=D_{\boldsymbol{x}}\boldsymbol{f}(\boldsymbol{x}^*,I^*)$ be the Jacobian matrix. Differentiating $\boldsymbol{f}(\boldsymbol{x}(I),I)=0$ with respect to $I$ gives
\[
J \frac{d\boldsymbol{x}}{dI} + \frac{\partial\boldsymbol{f}}{\partial I} = 0.
\]
Since \(I\) appears only in \(f_1\), \(\partial\boldsymbol{f}/\partial I\) can be nonzero only in its first component.
The \emph{homeostasis matrix} $H$ is obtained from the Jacobian matrix $J$ by deleting the row of the input node $x_1$ and the column of the output node $x_n$. The following result is obtained from Cramer's rule and the non-degeneracy of the steady state.

\begin{proposition}[\cite{GolubitskyStewart2017,WangEtAl2021}]
\label{prop:homeostasis_matrix}

Let $(\boldsymbol{x}^*,I^*)$ be a non-degenerate steady state of
\eqref{eq:input_output_system}, and suppose that $\frac{\partial f_1}{\partial I}(\boldsymbol{x}^*,I^*) \neq 0$. Then the
system exhibits infinitesimal homeostasis at $I=I^*$ if and only if 
\[
\det (H)=0.
\]
\end{proposition}

\section{Infinitesimal homeostasis in classical mass-action systems}
\label{sec:classical}

Throughout this paper, we impose the following assumptions on the reaction networks $G$.

\begin{assumption}
\label{assumption:network}

The reaction network $G$ has two species $A$ and $B$, is \emph{binary, weakly reversible, and deficiency zero}, and contains at least one distinguished inflow reaction of the form $0\to A$ or $0\to2A$. The rate constant $I>0$ of the distinguished inflow serves as the input parameter, and the steady state concentration of $B$ is taken as the output.
\end{assumption}

These assumptions define a restricted but natural class of reaction networks. Binary complexes occur frequently in biochemical reaction systems and already allow both monomolecular and bimolecular interactions, while inflow reactions provide a natural mechanism through which an external input enters the system. Moreover, weak reversibility and deficiency zero allow us to apply the Deficiency Zero Theorem, which gives strong control of positive steady states and makes a systematic study of their dependence on the input possible.

Even with these assumptions, there are numerous possible networks. In this two-species setting, weak reversibility and zero deficiency imply that the number of complexes $3 \leq m\leq4$. Hence, only networks with three or four complexes need to be considered.
For three complexes, the possible complex sets are
\[
\{0,A,B\},\quad \{0,A,2B\},\quad \{0,A,A+B\},\quad
\{0,2A,B\},\quad \{0,2A,2B\},\quad \{0,2A,A+B\}.
\]
For each of these six choices, there are $13$ weakly reversible reaction graphs containing the distinguished inflow. For example, for the complex set $\{0,A,B\}$ with distinguished inflow $0\to A$, the $13$ possible networks are
\[
\underbrace{0 \mathrel{\substack{\longrightarrow\\[-0.45ex]\dashleftarrow}} A \mathrel{\substack{\longrightarrow\\[-0.45ex]\dashleftarrow}} B \mathrel{\substack{\longrightarrow\\[-0.45ex]\dashleftarrow}} 0}_{\text{8 networks}} \qquad
\underbrace{0 \rightleftarrows A \mathrel{\substack{\longleftarrow\\[-0.45ex]\dashrightarrow}} B \mathrel{\substack{\longleftarrow\\[-0.45ex]\dashrightarrow}} 0}_{\text{3 extra networks}} \qquad
B \rightleftarrows 0\rightleftarrows A \qquad
0\rightleftarrows A\rightleftarrows B
\]
Here, each dashed arrow denotes an optional reaction. The same $13$ graph structures arise for each of the other five complex sets by replacing $A$ and $B$ with the corresponding complexes. Hence, there are $6\cdot13=78$ three-complex networks.
Finally, in the four-complex case, the network must consist of two reversible pairs, one of which contains the distinguished inflow. For example, one such network is
\[
0\rightleftarrows A \qquad 
B\rightleftarrows2B.
\]
There are five such networks when the distinguished inflow is $0\to A$ and five when it is $0\to2A$, giving $10$ additional networks. Thus, we consider a total of $78+10=88$ reaction networks.

Among the $88$ networks, $25$ can exhibit infinitesimal homeostasis. These networks fall naturally into four classes:
\begin{enumerate}[label=(\roman*)]
\item \label{case:perfect-one} 12 networks with complex sets $\{0,A,B\}$, $\{0,A,2B\}$, $\{0,2A,B\}$, or $\{0,2A,2B\}$;

\item \label{case:perfect-two} 5 networks with complex set $\{0,A,A+B\}$;

\item \label{case:perfect-three} 3 networks with complex sets $\{0,A,B,2B\}$, $\{0,A,2A,A+B\}$, or $\{0,2A,B,2B\}$;

\item \label{case:nontrivial} 5 networks with complex set $\{0,2A,A+B\}$.
\end{enumerate}
The $20$ networks in classes~\ref{case:perfect-one}--\ref{case:perfect-three} exhibit perfect homeostasis: the steady state output $B^*$ is independent of the input $I$. In contrast, the 5 networks in class~(iv) can exhibit nontrivial infinitesimal homeostasis, with some cases requiring additional conditions on the reaction rate constants. 
In the rest of this section, we first derive a general criterion that explains why the remaining $63$ networks fail under classical mass-action kinetics, then analyze the cases of perfect homeostasis, and finally study the five networks that can exhibit nontrivial infinitesimal homeostasis.

\subsection{Infinitesimal homeostasis criterion and classification}
\label{subsec:cma-classification}

We first consider the $78$ three-complex networks. We use the following notation for the two nonzero complexes:
\begin{equation} \label{notation:nonzero_complex}
\begin{split}
\boldsymbol{y}_A = aA \quad & \text{ (the complex receiving the distinguished inflow)},
\\ \boldsymbol{y}_B = bB+cA \quad & \text{ (the complex containing the output species $B$)},
\end{split}
\end{equation}
where $a\in\{1,2\}$ and $(b,c)\in\{(1,0),(2,0),(1,1)\}$.
Further, we use the following notation for the rate constants of the possible reactions:
\begin{equation} \label{notation:reaction_rates}
0 \xrightleftharpoons[k_B]{I_B} \boldsymbol{y}_B
\qquad \quad
0 \xrightleftharpoons[k_A]{I} \boldsymbol{y}_A
\qquad \quad
\boldsymbol{y}_A \xrightleftharpoons[k_{BA}]{k_{AB}} \boldsymbol{y}_B
\end{equation}
where the rate constant of an absent reaction is set equal to zero, while the distinguished inflow $0\xrightarrow{I}\boldsymbol{y}_A$ is always present.

\begin{lemma}
\label{lem:three-complex-criterion}

Under the notation in \eqref{notation:nonzero_complex} and \eqref{notation:reaction_rates}, for every three-complex network $G$ satisfying Assumption \ref{assumption:network} and each $I>0$, $(G,\boldsymbol{k})$ admits a unique non-degenerate positive steady state $(x_A^*(I),x_B^*(I))$. The output species $B$ exhibits infinitesimal homeostasis at $I$ if and only if
\begin{equation} \label{eq:three-complex-criterion}
(a-c)k_{AB}(x_A^*(I))^a-cI_B=0.
\end{equation}
\end{lemma}

\begin{proof}

Following Assumption~\ref{assumption:network} and the notation above, we obtain
\[
\frac{d x_B}{dt}
=b\left(I_B+k_{AB}x_A^a-(k_B+k_{BA})x_A^cx_B^b\right).
\]
By Theorem \ref{thm:deficiency_zero}, the system is complex-balanced and the positive steady state $(x_A^*,x_B^*)$ is non-degenerate and it satisfies
\[
I_B+k_{AB}(x_A^*)^a=(k_B+k_{BA})(x_A^*)^c(x_B^*)^b.
\]
By Proposition \ref{prop:homeostasis_matrix}, the homeostasis condition $\det (H)=0$ at $(x_A^*,x_B^*)$ gives
\[
\begin{aligned}
\frac{\partial }{\partial x_A} \Big( \frac{d x_B}{dt} \Big) \Big|_{(x_A^*,x_B^*)}
& =b\left(ak_{AB}(x_A^*)^{a-1}
-c(k_B+k_{BA})(x_A^*)^{c-1}(x_B^*)^b\right)
\\& =\frac{b}{x_A^*}\left((a-c)k_{AB}(x_A^*)^a-cI_B\right) = 0.
\end{aligned}
\]
Since $b>0$ and $x_A^*>0$, this is equivalent to \eqref{eq:three-complex-criterion}.
\end{proof}

\paragraph{Classification of three-complex networks.}
\label{para:classification-three-complex}

Lemma~\ref{lem:three-complex-criterion} provides a criterion for infinitesimal homeostasis in three-complex networks. We divide the $78$ three-complex networks into three cases based on whether the reactions $\boldsymbol{y}_A\to \boldsymbol{y}_B$ and $0\to \boldsymbol{y}_B$ are present.

\smallskip

\textit{Case 1: $\boldsymbol{y}_A\to \boldsymbol{y}_B \notin G$.}
Weak reversibility implies that $0\to \boldsymbol{y}_B \in G$ and $I_B>0$. The homeostasis condition \eqref{eq:three-complex-criterion} in Lemma~\ref{lem:three-complex-criterion} becomes
\[
cI_B=0.
\]
Hence, infinitesimal homeostasis occurs if and only if $c=0$. This corresponds to the four complex sets $\{0,A,B\}$, $\{0,A,2B\}$, $\{0,2A,B\}$, and $\{0,2A,2B\}$. For each complex set, there are three weakly reversible network structures with $k_{AB}=0$, giving $12$ networks that exhibit infinitesimal homeostasis. For the remaining two complex sets $\{0, A, A+B\}$ and $\{0,2A, A+B\}$, we have $c=1$, so the corresponding six networks cannot exhibit infinitesimal homeostasis.

\smallskip

\textit{Case 2: $\boldsymbol{y}_A\to \boldsymbol{y}_B \in G$ and $0\to \boldsymbol{y}_B \notin G$.}
The homeostasis condition becomes
\[
(a-c)k_{AB}(x_A^*(I))^a=0.
\]
Since $k_{AB}>0$ and $x_A^*(I)>0$, this holds if and only if $a=c$. Among the six possible complex sets, this occurs only for $\{0, A, A+B\}$. There are five weakly reversible network structures with this complex set and $I_B=0$, giving five additional networks that exhibit infinitesimal homeostasis. The other $25$ networks in this case cannot exhibit infinitesimal homeostasis.

\smallskip

\textit{Case 3: $\boldsymbol{y}_A\to \boldsymbol{y}_B \in G$ and $0\to \boldsymbol{y}_B \in G$.}
If $c=0$, then the homeostasis condition becomes
\[
ak_{AB}(x_A^*(I))^a=0,
\]
which is impossible. If $a=c=1$, corresponding to the complex set $\{0,A,A+B\}$, the homeostasis condition reduces to $I_B=0$, which is again impossible. Therefore, the only remaining possibility is $a=2$ and $b=c=1$, corresponding to the complex set $\{0,2A,A+B\}$. In this case, the homeostasis condition is
\[
k_{AB}(x_A^*(I))^2=I_B.
\]
There are five weakly reversible networks with this complex set containing both $0\to A+B$ and $2A\to A+B$, and these five networks can exhibit infinitesimal homeostasis. The other $25$ networks in this case cannot exhibit infinitesimal homeostasis.

Therefore, among the $78$ three-complex networks, $22$ can exhibit infinitesimal homeostasis, while the remaining $56=6+25+25$ networks cannot.
\qed

\medskip 

We next consider the $10$ four-complex networks. Each consists of two reversible pairs. We use the following notation for their complexes and reaction rate constants:
\begin{equation} \label{notation:two_pair}
\underbrace{0 \xrightleftharpoons[k_A]{I} \boldsymbol{y}_A}_{\substack{\text{the pair containing}\\ \text{the distinguished inflow}}}
\qquad \qquad
\underbrace{\boldsymbol{y} \xrightleftharpoons[k_{zy}]{k_{yz}} \boldsymbol{z}}_{\substack{\text{the pair containing}\\ \text{the output species $B$}}}
\end{equation}
where $\boldsymbol{y}_A=aA$ with $a\in\{1,2\}$, $\boldsymbol{y}=y_1A+y_2B$, and $\boldsymbol{z}=z_1A+z_2B$. Since the stoichiometric subspace is two-dimensional, we have $y_2\neq z_2$.

\begin{lemma} \label{lem:four-complex-criterion}

Under the notation in \eqref{notation:two_pair}, for every four-complex network $G$ satisfying Assumption~\ref{assumption:network} and each $I>0$, $(G,\boldsymbol{k})$ admits a unique non-degenerate positive steady state $(x_A^*(I),x_B^*(I))$ satisfying
\begin{equation} \label{eq:four-complex-criterion}
\frac{d x_B^*(I)}{dI}
=-\frac{z_1-y_1}{a(z_2-y_2)}\frac{x_B^*(I)}{I}.
\end{equation}
Then the output species $B$ exhibits infinitesimal homeostasis at $I$ if and only if $y_1=z_1$. Consequently, it exhibits perfect homeostasis.
\end{lemma}

\begin{proof}

By Theorem~\ref{thm:deficiency_zero}, the system is complex-balanced, and its positive steady state $(x_A^*,x_B^*)$ is non-degenerate. Following the notation in \eqref{notation:two_pair}, it satisfies
\[
I=k_A(x_A^*)^a
\qquad \text{and} \qquad
k_{yz}(x_A^*)^{y_1}(x_B^*)^{y_2}
=
k_{zy}(x_A^*)^{z_1}(x_B^*)^{z_2}.
\]
Taking logarithms of both equations and differentiating with respect to $\log I$ gives
\begin{equation}
\notag
\begin{split}
\frac{d\log x_A^*(I)}{d\log I}
&=\frac{1}{a},\\
(y_1-z_1)\frac{d\log x_A^*(I)}{d\log I}
&=(z_2-y_2)\frac{d\log x_B^*(I)}{d\log I}.
\end{split}
\end{equation}
Since $y_2\neq z_2$, we obtain
\[
\frac{d\log x_B^*(I)}{d\log I}
=-\frac{z_1-y_1}{a(z_2-y_2)}.
\]
This further implies that
\[
\frac{dx_B^*(I)}{dI}
= \frac{d\log x_B^*(I)}{d\log I} \frac{x_B^*(I)}{I}
=-\frac{z_1-y_1}{a(z_2-y_2)} \frac{x_B^*(I)}{I}.
\]
Thus, infinitesimal homeostasis occurs if and only if $y_1=z_1$.
Moreover, if $y_1=z_1$, we have
\[
k_{yz}(x_B^*)^{y_2}
=
k_{zy}(x_B^*)^{z_2},
\]
so $x_B^*$ is independent of $I$. Hence, the output exhibits perfect homeostasis.
\end{proof}

\paragraph{Classification of four-complex networks.}
\label{para:classification-four-complex}

By Lemma~\ref{lem:four-complex-criterion}, infinitesimal homeostasis occurs if and only if $y_1=z_1$, in which case the homeostasis is perfect. We divide the $10$ four-complex networks into two cases according to the distinguished inflow.

\smallskip

\textit{Case 1: $0\to A \in G$.}
In this case, one reversible pair is $0\rightleftarrows A$, and the second reversible pair has five possibilities:
\[
B\rightleftarrows2A \qquad 
B\rightleftarrows2B \qquad
2A\rightleftarrows A+B \qquad 
2A\rightleftarrows2B \qquad
A+B\rightleftarrows2B
\]
Among these, only $B\rightleftarrows2B$ satisfies $y_1=z_1$. Hence, exactly one network exhibits infinitesimal homeostasis, while the remaining four cannot.

\smallskip

\textit{Case 2: $0\to2A \in G$.}
Similarly, one reversible pair is $0\rightleftarrows2A$, and the second reversible pair has five possibilities:
\[
A\rightleftarrows B \qquad 
A\rightleftarrows A+B \qquad
A\rightleftarrows2B \qquad 
B\rightleftarrows2B \qquad
A+B\rightleftarrows2B.
\]
Among these, the two reversible pairs $A\rightleftarrows A+B$ and $B\rightleftarrows2B$ satisfy $y_1=z_1$. Hence, two networks exhibit infinitesimal homeostasis, while the remaining three cannot.

Therefore, among the $10$ four-complex networks, $3$ exhibit perfect homeostasis, while the remaining $7=4+3$ cannot exhibit infinitesimal homeostasis.
\qed

\medskip

To summarize, combining the three-complex and four-complex cases, among the $88$ networks, $63=56+7$ cannot exhibit infinitesimal homeostasis. Among the remaining $25$ networks, we show in the next two subsections that $20$ exhibit perfect homeostasis, while the remaining five, all with complex set $\{0,2A, A+B\}$, exhibit nontrivial infinitesimal homeostasis, subject in some cases to additional conditions on the reaction rate constants.

\subsection{Perfect homeostasis}
\label{subsec:cma-perfect}

We now show that the $20$ networks in classes~\ref{case:perfect-one}--\ref{case:perfect-three} exhibit perfect homeostasis. In Section~\ref{subsec:cma-classification}, we have already shown that the three four-complex networks in class~\ref{case:perfect-three} exhibit perfect homeostasis. Therefore, it remains to consider classes~\ref{case:perfect-one} and~\ref{case:perfect-two}.
Throughout this subsection, we use the notation introduced in \eqref{notation:nonzero_complex} and \eqref{notation:reaction_rates}.

\paragraph{Class~\ref{case:perfect-one}:  $12$ networks with complex sets $\{0,A,B\}$, $\{0,A,2B\}$, $\{0,2A,B\}$, or $\{0,2A,2B\}$.}

In these four complex sets, we have $\boldsymbol{y}_A=aA, \boldsymbol{y}_B=bB$ with $1\leq a,b \leq 2$. For each complex set, there are three weakly reversible networks with $\boldsymbol{y}_A\to \boldsymbol{y}_B\notin G$ as follows:
\[
0\to \boldsymbol{y}_B\to \boldsymbol{y}_A\rightleftarrows0
\qquad \quad
\boldsymbol{y}_A\rightleftarrows0\rightleftarrows \boldsymbol{y}_B
\qquad \quad
0\rightleftarrows \boldsymbol{y}_B\to \boldsymbol{y}_A\rightleftarrows0.
\]
This gives $12$ three-complex networks. At the positive steady state $(x_A^*,x_B^*)$, the complex-balanced condition at $\boldsymbol{y}_B$ gives
\[
I_B=(k_B+k_{BA})(x_B^*)^b.
\]
This implies that
\[
x_B^*=\left(\frac{I_B}{k_B+k_{BA}}\right)^{1/b},
\]
which is independent of the input $I$. Thus, all networks in class~\ref{case:perfect-one} exhibit perfect homeostasis.
\qed

\paragraph{Class~\ref{case:perfect-two}: $5$ networks with complex set $\{0,A,A+B\}$.}

In this case, we have $\boldsymbol{y}_A=A$ and $\boldsymbol{y}_B=A+B$. There are five weakly reversible networks with $0\to A+B\notin G$:
\[
\underbrace{0 \mathrel{\substack{\longrightarrow\\[-0.45ex]\dashleftarrow}} A
\mathrel{\substack{\longrightarrow\\[-0.45ex]\dashleftarrow}} A+B \to 0}_{\text{$4$ networks}}
\qquad\qquad
0\rightleftarrows A\rightleftarrows A+B.
\]
Here, each dashed arrow denotes an optional reaction. At the positive steady state $(x_A^*,x_B^*)$, the complex-balanced condition at $A+B$ gives
\[
k_{AB}x_A^*=(k_B+k_{BA})x_A^*x_B^*.
\]
Since $x_A^*>0$, we have
\[
x_B^*=\frac{k_{AB}}{k_B+k_{BA}},
\]
which is independent of $I$. Thus, all networks in class~\ref{case:perfect-two} exhibit perfect homeostasis.
\qed

\medskip

To summarize, the $12$ networks in class~\ref{case:perfect-one}, the five networks in class~\ref{case:perfect-two}, and the three networks in class~\ref{case:perfect-three} (see Lemma \ref{lem:four-complex-criterion} and \nameref{para:classification-four-complex}) give a total of $12+5+3=20$ networks that exhibit perfect homeostasis.

\subsection{Nontrivial infinitesimal homeostasis}
\label{subsec:cma-nontrivial}

We now consider the remaining five networks in class~\ref{case:nontrivial}. We show that these networks can exhibit nontrivial infinitesimal homeostasis, subject in some cases to conditions on the reaction rate constants. Throughout this subsection, we use the notation introduced in \eqref{notation:nonzero_complex} and \eqref{notation:reaction_rates}.

\paragraph{Class~\ref{case:nontrivial}: $5$ networks with complex set $\{0,2A,A+B\}$.}

In this complex set, we have $\boldsymbol{y}_A=2A$ and $\boldsymbol{y}_B=A+B$. There are five weakly reversible networks as follows:
\[
\underbrace{
0 \mathrel{\substack{\longrightarrow\\[-0.45ex]\dashleftarrow}} 2A
\mathrel{\substack{\longrightarrow\\[-0.45ex]\dashleftarrow}} A+B \rightleftarrows0
}_{\text{$4$ networks}}
\qquad \qquad
0 \rightleftarrows 2A \rightleftarrows A+B \leftarrow 0.
\]
Here, each dashed arrow denotes an optional reaction. At the positive steady state $(x_A^*,x_B^*)$, the complex-balanced conditions at $A+B$ and $2A$ give
\begin{equation}
\label{eq1:nontrivial-nfinitesimal-mas}
\begin{split}
I_B+k_{AB}(x_A^*)^2
&=(k_B+k_{BA})x_A^*x_B^*,\\
I+k_{BA}x_A^*x_B^*
&=(k_A+k_{AB})(x_A^*)^2.
\end{split}
\end{equation}
This implies that
\begin{equation}
\label{eq2:nontrivial-nfinitesimal-mas}
I=
\left(
k_A+\frac{k_{AB}k_B}{k_B+k_{BA}}
\right)(x_A^*)^2
-\frac{k_{BA}}{k_B+k_{BA}}I_B.
\end{equation}
Since the coefficient $k_A+\frac{k_{AB}k_B}{k_B+k_{BA}}>0$ for all five networks, $(x_A^*)^2$ is strictly increasing with $I$. By Lemma~\ref{lem:three-complex-criterion}, infinitesimal homeostasis occurs if and only if
\[
k_{AB}(x_A^*)^2=I_B.
\]
Since $(x_A^*)^2$ is strictly increasing with $I$, this condition can hold for at most one value of $I$, and hence any infinitesimal homeostasis is nontrivial. Combining this condition with \eqref{eq2:nontrivial-nfinitesimal-mas}, we obtain the homeostatic input
\begin{equation}
\label{eq3:nontrivial-nfinitesimal-mas}
I^*
=
I_B\left(
\frac{k_A}{k_{AB}}
+
\frac{k_B-k_{BA}}{k_B+k_{BA}}
\right).
\end{equation}
It remains to determine when $I^*>0$ for the five network structures above.
\qed

\paragraph{Unconditional nontrivial infinitesimal homeostasis.}

Consider the following two networks:
\[
0\to2A\to A+B\rightleftarrows0
\qquad\qquad
0\rightleftarrows2A\to A+B\rightleftarrows0
\]
For both networks, $k_{BA}=0$ and $k_B>0$. By \eqref{eq3:nontrivial-nfinitesimal-mas}, we have
\[
I^*=I_B\left(1+\frac{k_A}{k_{AB}}\right)>0,
\]
where $k_A=0$ for the first network. Thus, both networks exhibit nontrivial infinitesimal homeostasis for all positive reaction rate constants.
\qed

\paragraph{Conditional nontrivial infinitesimal homeostasis.}

Consider the following three networks:
\[
0\rightleftarrows2A\rightleftarrows A+B\leftarrow0
\qquad\qquad
0\to2A\rightleftarrows A+B\rightleftarrows0
\qquad\qquad
0\rightleftarrows2A\rightleftarrows A+B\rightleftarrows0.
\]
Recall from \eqref{eq3:nontrivial-nfinitesimal-mas} that
\[
I^*
=
I_B\left(
\frac{k_A}{k_{AB}}
+
\frac{k_B-k_{BA}}{k_B+k_{BA}}
\right).
\]
For the first network, $k_B=0$, so
$I^*=I_B\left(\frac{k_A}{k_{AB}}-1\right)>0$
if and only if $k_A>k_{AB}$. For the second network, $k_A=0$, so
$I^*=I_B\left(\frac{k_B-k_{BA}}{k_B+k_{BA}}\right)>0$
if and only if $k_B>k_{BA}$. For the third network, all reaction rate constants are positive, and $I^*>0$ if and only if
\[
\frac{k_A}{k_{AB}}
+
\frac{k_B-k_{BA}}{k_B+k_{BA}}>0.
\]
Hence, these three networks exhibit nontrivial infinitesimal homeostasis precisely under the respective conditions above.
\qed

\medskip

To summarize, all five networks in class~\ref{case:nontrivial} can exhibit nontrivial infinitesimal homeostasis. The first two do so for all positive reaction rate constants, while the remaining three require the respective conditions above.

\section{Infinitesimal homeostasis in generalized mass-action systems}
\label{sec:gmas-rescue}

In Section~\ref{sec:classical}, we identified $63$ networks that cannot exhibit infinitesimal homeostasis under classical mass-action systems $(G,\boldsymbol{k})$. We now investigate whether generalized mass-action systems $(G,\widetilde G,\boldsymbol{k})$ can restore homeostasis in these networks (\emph{GMAS rescue}; see Definition~\ref{def:gmas-rescue}) and how the structures of $G$ and $\widetilde G$ determine the possibility and type of homeostasis.

Throughout this section, we impose the following assumption on the kinetic-order graph $\widetilde G$.

\begin{assumption}
\label{assumption:network_GMAS}

The kinetic-order graph $\widetilde G$ has non-negative kinetic complexes and kinetic deficiency zero. We also assume $\widetilde 0=0$, so the distinguished inflow retains its constant rate $I$.
\end{assumption}

\subsection{GMAS rescue in three-complex networks}
\label{subsec:gmas-three-complex}

Following the notation in \eqref{notation:nonzero_complex} and \eqref{notation:reaction_rates}, we first consider three-complex networks with complex set $\{0,\boldsymbol{y}_A,\boldsymbol{y}_B\}$, where $\boldsymbol{y}_A$ receives the distinguished input and $\boldsymbol{y}_B$ contains the output species $B$. For the corresponding kinetic complexes, we use the following notation:
\begin{equation} \label{notation:nonzero_complex_gmas}
\widetilde{\boldsymbol{y}}_A = \alpha A+\beta B,
\qquad
\widetilde{\boldsymbol{y}}_B = \gamma A+\delta B,
\qquad
\text{where $\alpha,\beta,\gamma,\delta\geq0$}.
\end{equation}
The kinetic deficiency zero condition in Assumption \ref{assumption:network_GMAS} implies that $\alpha\delta-\beta\gamma\neq0$.
By Theorem \ref{thm:kinetic_deficiency_zero}, weak reversibility and kinetic deficiency zero allow us to parametrize complex-balanced steady states and study their dependence on the input $I$.
We now show that the possibility and type of GMAS rescue depend on the presence or absence of the two reactions
\[
0\to \boldsymbol{y}_B
\qquad\text{and}\qquad
\boldsymbol{y}_A\to \boldsymbol{y}_B.
\]

\begin{lemma}
\label{lem:gmas-three-complex-criterion}

Under the notation in \eqref{notation:nonzero_complex}, \eqref{notation:reaction_rates}, and \eqref{notation:nonzero_complex_gmas}, for every three-complex network $G$ and its kinetic-order graph $\widetilde G$ satisfying Assumptions~\ref{assumption:network} and~\ref{assumption:network_GMAS}, respectively, $(G,\widetilde G,\boldsymbol{k})$ admits a unique positive steady state $(x_A^*(I),x_B^*(I))$ for each $I>0$. The output species $B$ exhibits infinitesimal homeostasis at $I$ if and only if
\begin{equation} \label{eq:gmas-three-complex-criterion}
(\alpha-\gamma)k_{AB}
(x_A^*(I))^\alpha(x_B^*(I))^\beta
-\gamma I_B=0.
\end{equation}
\end{lemma}

\begin{proof}

By Theorem \ref{thm:kinetic_deficiency_zero}, the steady state $(x_A^*(I),x_B^*(I))$ is complex-balanced for each $I>0$.
For simplicity, we denote the kinetic monomials associated with $\widetilde{\boldsymbol{y}}_A$ and $\widetilde{\boldsymbol{y}}_B$ in \eqref{notation:nonzero_complex_gmas} by
\[
u (I) = (x_A^* (I))^\alpha(x_B^* (I))^\beta,
\qquad
v (I) = (x_A^* (I))^\gamma(x_B^* (I))^\delta.
\]
Following the notation in \eqref{notation:reaction_rates}, the complex-balanced conditions at $\boldsymbol{y}_A$ and $\boldsymbol{y}_B$ give 
\begin{equation} \label{eq:gmas-three-complex-balance}
\begin{split}
I+k_{BA}v&=(k_A+k_{AB})u,\\
I_B+k_{AB}u&=(k_B+k_{BA})v.
\end{split}
\end{equation}
Then we compute
\begin{equation} \label{eq:gmas-three-complex-input}
I=
\left(
k_A+\frac{k_{AB}k_B}{k_B+k_{BA}}
\right)u
-\frac{k_{BA}}{k_B+k_{BA}}I_B.
\end{equation}
Since $G$ is weakly reversible, the rate constants $k_A$ and $k_B$ cannot both vanish. Thus, we have $k_A+\frac{k_{AB}k_B}{k_B+k_{BA}} > 0$ and $u$ is strictly increasing with $I$. 
On the other hand, the definitions of $u$ and $v$ imply that
\[
\log x_B^*
=
\frac{\alpha\log v-\gamma\log u}
{\alpha\delta-\beta\gamma}.
\]
Using $v= \frac{I_B+k_{AB}u}{k_B+k_{BA}}$ from \eqref{eq:gmas-three-complex-balance} and differentiating with respect to $I$, we obtain
\[
\frac{1}{x_B^*}\frac{dx_B^*}{dI}
=
\frac{1}{\alpha\delta-\beta\gamma}
\left(
\frac{\alpha k_{AB}}{I_B+k_{AB}u}
-\frac{\gamma}{u}
\right)\frac{du}{dI}.
\]
Since $du/dI>0$ and $\alpha\delta-\beta\gamma\neq0$, infinitesimal homeostasis occurs if and only if
\[
(\alpha-\gamma)k_{AB}u-\gamma I_B=0,
\]
which is equivalent to \eqref{eq:gmas-three-complex-criterion}.
\end{proof}

\begin{remark}
\label{rmk:non-degenerate}

The unique positive steady state $(x_A^*(I),x_B^*(I))$ in Lemma~\ref{lem:gmas-three-complex-criterion} is also non-degenerate for each $I>0$. Indeed, the Jacobian $J$ at $(x_A^*,x_B^*)$ satisfies
\[
\det J
= ab\left[k_A(k_B+k_{BA})+k_{AB}k_B\right]
(x_A^*)^{\alpha+\gamma-1}(x_B^*)^{\beta+\delta-1}
(\alpha\delta-\beta\gamma).
\]
By \eqref{notation:nonzero_complex} and weak reversibility, we have $a, b, k_A(k_B+k_{BA})+k_{AB}k_B>0$. Moreover, $\alpha\delta-\beta\gamma\neq0$ by kinetic deficiency zero. Therefore, $\det J\neq0$ and the positive steady state is non-degenerate.
\end{remark}

The criterion in Lemma~\ref{lem:gmas-three-complex-criterion} leads to the following graphical characterization of GMAS rescue in three-complex networks.

\begin{theorem}[Graphical characterization of GMAS rescue in three-complex networks]
\label{thm:gmas-three-complex-rescue}

Under the notation in \eqref{notation:nonzero_complex}, \eqref{notation:reaction_rates}, and \eqref{notation:nonzero_complex_gmas}, for every three-complex network $G$ and kinetic-order graph $\widetilde G$ satisfying Assumptions~\ref{assumption:network} and~\ref{assumption:network_GMAS}, respectively, infinitesimal homeostasis in $(G,\widetilde G,\boldsymbol{k})$ is characterized by the following three cases.

\begin{enumerate}[label=(\roman*)]
\item If $\boldsymbol{y}_A\to\boldsymbol{y}_B\notin G$, then infinitesimal homeostasis occurs if and only if $\gamma=0$. In this case, the homeostasis is perfect.

\item If $\boldsymbol{y}_A\to\boldsymbol{y}_B\in G$ and $0\to\boldsymbol{y}_B\notin G$, then infinitesimal homeostasis occurs if and only if $\alpha=\gamma$. In this case, the homeostasis is perfect.

\item If $\boldsymbol{y}_A\to\boldsymbol{y}_B\in G$ and $0\to\boldsymbol{y}_B\in G$, then infinitesimal homeostasis occurs if and only if $\alpha>0$ and
\begin{equation}
\label{eq:gmas-nontrivial-order-condition}
\frac{k_{AB}k_{BA}}
{(k_A+k_{AB})(k_B+k_{BA})}
<
\frac{\gamma}{\alpha}<1.
\end{equation}
In this case, the homeostasis is nontrivial and occurs at a unique positive input.
\end{enumerate}

Consequently, all $56$ three-complex networks that fail under classical mass-action kinetics (see \nameref{para:classification-three-complex}) admit a GMAS rescue. Among them, $31$ admit perfect rescue, while the remaining $25$ admit nontrivial rescue.
\end{theorem}

\begin{proof}

By Lemma~\ref{lem:gmas-three-complex-criterion}, let $(x_A^*(I),x_B^*(I))$ denote the complex-balanced steady state for each $I>0$, and write $u (I) = (x_A^* (I))^\alpha(x_B^* (I))^\beta$.
The infinitesimal homeostasis condition can be rewritten as
\begin{equation} \label{eq:gmas-graphical-criterion}
\alpha \Big( \frac{k_{AB} u (I) }{I_B + k_{AB} u (I) } \Big) = \gamma.
\end{equation}
Following the notation in \eqref{notation:reaction_rates}, $I_B$ and $k_{AB} u$ represent the incoming flux at $\boldsymbol{y}_B$ from $0$ and $\boldsymbol{y}_A$, respectively. Thus, the fraction $\frac{k_{AB}u}{I_B+k_{AB}u}$ in \eqref{eq:gmas-graphical-criterion} represents the proportion of the total incoming flux at $\boldsymbol{y}_B$ contributed by the reaction $\boldsymbol{y}_A\to\boldsymbol{y}_B$. 
We now consider three cases according to the presence or absence of two reactions $0\to \boldsymbol{y}_B$ and $\boldsymbol{y}_A\to \boldsymbol{y}_B$.

\smallskip

\textit{Case 1: $\boldsymbol{y}_A\to\boldsymbol{y}_B\notin G$.}
In this case, $k_{AB}=0$, so the fraction in \eqref{eq:gmas-graphical-criterion} is identically zero. Moreover, weak reversibility implies $0\to\boldsymbol{y}_B\in G$. Thus, infinitesimal homeostasis occurs if and only if $\gamma=0$. Since this condition holds for all $I>0$, the homeostasis is perfect.
For example, consider the reaction network
\[
\boldsymbol{y}_A \xrightleftharpoons[I]{k_A} 0 \xrightleftharpoons[k_B]{I_B} \boldsymbol{y}_B
\qquad
\text{with $\boldsymbol{y}_A=A$ and $\boldsymbol{y}_B=A+B$},
\]
and choose the kinetic complexes $\widetilde{\boldsymbol{y}}_A=A$ and $\widetilde{\boldsymbol{y}}_B=2B$. The complex-balanced condition at $\boldsymbol{y}_B$ gives $x_B^* = \sqrt{I_B/k_B}$, which is independent of $I$. Hence, the system exhibits perfect homeostasis.

\smallskip

\textit{Case 2: $\boldsymbol{y}_A\to\boldsymbol{y}_B\in G$ and $0\to\boldsymbol{y}_B\notin G$.}
In this case, $k_{AB}>0$ and $I_B=0$, so the fraction in \eqref{eq:gmas-graphical-criterion} is identically one. Thus, infinitesimal homeostasis occurs if and only if $\alpha=\gamma$, which again gives perfect homeostasis. 
For example, consider the reaction network
\[
0\xrightarrow{I}\boldsymbol{y}_A
\xrightarrow{k_{AB}}\boldsymbol{y}_B
\xrightarrow{k_B}0
\qquad
\text{with $\boldsymbol{y}_A=2A$ and $\boldsymbol{y}_B=A+B$},
\]
and choose the kinetic complexes $\widetilde{\boldsymbol{y}}_A=A$ and $\widetilde{\boldsymbol{y}}_B=A+B$. The complex-balanced condition at $\boldsymbol{y}_B$ gives $x_B^*(I)=k_{AB}/k_B$, which implies that the system exhibits perfect homeostasis.

\smallskip

\textit{Case 3: $\boldsymbol{y}_A\to\boldsymbol{y}_B\in G$ and $0\to\boldsymbol{y}_B\in G$.}
In this case, $k_{AB}, I_B > 0$. From \eqref{eq:gmas-three-complex-input} in the proof of Lemma \ref{lem:gmas-three-complex-criterion}, $u(I)$ is strictly increasing with $I$. Since $u(I)>0$, we have $0<\frac{k_{AB}u(I)}{I_B+k_{AB}u(I)}<1$ and this fraction is also strictly increasing with $I$. Moreover, \eqref{eq:gmas-three-complex-input} implies that
\[
\begin{aligned}
\lim_{I\to0^+}\frac{k_{AB}u}{I_B+k_{AB}u}
&=
\frac{k_{AB}k_{BA}}
{(k_A+k_{AB})(k_B+k_{BA})}
\quad \text{ and } \quad
\lim_{I\to\infty}\frac{k_{AB}u}{I_B+k_{AB}u}
&=1.
\end{aligned}
\]
By \eqref{eq:gmas-graphical-criterion}, if $\alpha=0$, then $\gamma=0$, which is excluded by the kinetic deficiency zero condition $\alpha\delta-\beta\gamma\neq0$. Thus, infinitesimal homeostasis occurs if and only if $\alpha>0$ and
\[
\frac{k_{AB}k_{BA}}
{(k_A+k_{AB})(k_B+k_{BA})}
<
\frac{\gamma}{\alpha}<1.
\]
By weak reversibility, $k_A$ and $k_B$ cannot both vanish, so
\[
0\leq
\frac{k_{AB}k_{BA}}
{(k_A+k_{AB})(k_B+k_{BA})}<1.
\]
Thus, there exist kinetic orders $0 < \gamma < \alpha$ satisfying the condition~\eqref{eq:gmas-nontrivial-order-condition}. Furthermore, by the strict monotonicity of the fraction $\frac{k_{AB}u(I)}{I_B+k_{AB}u(I)}$, infinitesimal homeostasis occurs at a unique positive input and is therefore nontrivial.
Combining \eqref{eq:gmas-graphical-criterion} and \eqref{eq:gmas-three-complex-input}, we obtain the homeostatic input
\begin{equation}
\label{eq:gmas-three-complex-homeostatic-input}
I^*
=
I_B\left[
\left(
\frac{k_A}{k_{AB}}
+\frac{k_B}{k_B+k_{BA}}
\right)
\frac{\gamma}{\alpha-\gamma}
-\frac{k_{BA}}{k_B+k_{BA}}
\right].
\end{equation}
For example, consider the reaction network
\[
0\xrightarrow{I}\boldsymbol{y}_A
\xrightarrow{k_{AB}}\boldsymbol{y}_B
\xrightleftharpoons[I_B]{k_B}0
\qquad
\text{with $\boldsymbol{y}_A=A$ and $\boldsymbol{y}_B=A+B$},
\]
and choose the kinetic complexes $\widetilde{\boldsymbol{y}}_A=2A$ and $\widetilde{\boldsymbol{y}}_B=A+B$. By direct computation, we obtain
\[
x_B^*(I)=\frac{I+I_B}{k_B\sqrt{I/k_{AB}}},
\qquad \text{ and hence } \qquad
\frac{dx_B^*}{dI} \big|_{I=I_B}= 0.
\]
Thus, the system exhibits nontrivial infinitesimal homeostasis at $I=I_B$.

Finally, \nameref{para:classification-three-complex} identifies $56$ three-complex networks that fail to exhibit infinitesimal homeostasis under classical mass-action kinetics. The preceding analysis shows that all $56$ failures are rescuable under generalized mass-action systems, with $31=6+25$ failures in Cases 1 and 2 admitting perfect rescue and the remaining $25$ in Case 3 admitting nontrivial rescue.
\end{proof}

\begin{remark}

The graphical characterization in Theorem~\ref{thm:gmas-three-complex-rescue} can be understood through the two reactions entering $\boldsymbol{y}_B$. When both $0\to\boldsymbol{y}_B$ and $\boldsymbol{y}_A\to\boldsymbol{y}_B$ are present, the former provides a constant inflow, while the latter provides an input-dependent flux. Their relative contributions vary with $I$ and can match the prescribed kinetic-order ratio at a unique positive input, producing nontrivial infinitesimal homeostasis.

In contrast, when either reaction is absent, the relative contributions do not vary with $I$. Homeostasis then requires an exact relation between the kinetic orders, which holds for all positive input values and produces perfect homeostasis.
\end{remark}

\begin{remark}

Section~\ref{subsec:cma-nontrivial} shows that five three-complex networks in Case 3 exhibit nontrivial infinitesimal homeostasis under classical mass-action kinetics. Among them, two exhibit unconditional homeostasis when $k_{BA}=0$, while the remaining three exhibit conditional homeostasis when $k_{BA}>0$, subject to additional conditions on the rate constants.

In contrast, under generalized mass-action kinetics, all $25$ failures in Case 3 admit nontrivial GMAS rescue for any choice of positive rate constants. Indeed, by weak reversibility, the lower bound in \eqref{eq:gmas-nontrivial-order-condition} is always strictly less than one, so there exist kinetic orders $\alpha,\gamma$ satisfying this condition for any given rate constants. Thus, for every choice of positive rate constants, there exist kinetic orders that yield nontrivial GMAS rescue.
\end{remark}

\subsection{GMAS rescue in four-complex networks}
\label{subsec:gmas-four-complex}

We now consider the $10$ four-complex networks under the notation in \eqref{notation:two_pair}. 
We use the following notation for the corresponding kinetic complexes: 
\begin{equation} \label{notation:four-complex-gmas}
\widetilde{\boldsymbol{y}}_A = \alpha A+\beta B, \qquad
\widetilde{\boldsymbol{y}} = \gamma A+\delta B, \qquad
\widetilde{\boldsymbol{z}} = \eta A+ \theta B,
\qquad
\text{where $\alpha,\beta,\gamma,\delta,\eta,\theta \geq0$}.
\end{equation}
The kinetic deficiency zero condition in Assumption~\ref{assumption:network_GMAS} implies that
\begin{equation} \label{eq:gmas-four-complex-determinant}
\alpha(\theta-\delta)-\beta(\eta-\gamma)\neq0.
\end{equation}

Analogous to the three-complex case, Theorem~\ref{thm:kinetic_deficiency_zero} allows us to parametrize complex-balanced steady states and study their dependence on $I$. 
We now show that GMAS rescue occurs precisely when the kinetic reaction vector $\widetilde{\boldsymbol{z}}-\widetilde{\boldsymbol{y}}$ is parallel to the $B$-axis, that is, when $\gamma=\eta$. Moreover, such rescue is necessarily perfect.

\begin{theorem}[Graphical characterization of GMAS rescue in four-complex networks]
\label{thm:gmas-four-complex-rescue}

Under the notation in \eqref{notation:two_pair} and \eqref{notation:four-complex-gmas}, for every four-complex network $G$ and kinetic-order graph $\widetilde G$ satisfying Assumptions~\ref{assumption:network} and~\ref{assumption:network_GMAS}, respectively, $(G,\widetilde G,\boldsymbol{k})$ admits a unique positive steady state $(x_A^*(I),x_B^*(I))$ for each $I>0$. The output species $B$ exhibits infinitesimal homeostasis at $I$ if and only if 
\[
\gamma=\eta,
\qquad \text{ or equivalently } \qquad
\widetilde{\boldsymbol{z}}-\widetilde{\boldsymbol{y}}
\text{ is parallel to the }B\text{-axis}.
\]
Moreover, such homeostasis is necessarily perfect.
Consequently, all seven four-complex networks that fail under classical mass-action kinetics admit perfect GMAS rescue for any choice of positive rate constants.
\end{theorem}

\begin{proof}

By Theorem \ref{thm:kinetic_deficiency_zero}, the steady state $(x_A^*(I),x_B^*(I))$ is complex-balanced for each $I>0$.
Following the notation in \eqref{notation:four-complex-gmas}, the complex-balanced conditions at $\boldsymbol{y}_A$ and $\boldsymbol{y}$ give 
\begin{equation}
\label{eq:gmas-four-complex-balance}
\begin{split}
I & = k_A(x_A^*)^\alpha(x_B^*)^\beta,
\\ k_{yz}(x_A^*)^\gamma(x_B^*)^\delta
& = k_{zy}(x_A^*)^\eta(x_B^*)^\theta.
\end{split}
\end{equation}
Taking logarithms of \eqref{eq:gmas-four-complex-balance}, we obtain
\[
\begin{aligned}
\alpha\log x_A^*(I)+\beta\log x_B^*(I)
&=\log\frac{I}{k_A},\\
(\eta-\gamma)\log x_A^*(I)
+(\theta-\delta)\log x_B^*(I)
&=\log\frac{k_{yz}}{k_{zy}}.
\end{aligned}
\]
By \eqref{eq:gmas-four-complex-determinant}, kinetic deficiency zero implies $\alpha(\theta-\delta)-\beta(\eta-\gamma)\neq0$. Thus, this linear system uniquely determines the steady state $(x_A^*(I),x_B^*(I))$ for each $I>0$ and ensures it depends smoothly on $I$.
Moreover, $(x_A^*(I),x_B^*(I))$ is non-degenerate since the corresponding Jacobian matrix $J$ satisfies
\[
\det J=\frac{a(z_2-y_2)I k_{yz}(x_A^*)^\gamma(x_B^*)^\delta}{x_A^*x_B^*}\left[\alpha(\theta-\delta)-\beta(\eta-\gamma)\right] \neq 0.
\]
Differentiating the above equations with respect to $I$, we get
\[
\begin{aligned}
\frac{\alpha}{x_A^*}\frac{dx_A^*}{dI}
+\frac{\beta}{x_B^*}\frac{dx_B^*}{dI}
=\frac{1}{I}
\quad \text{ and } \quad
\frac{\eta-\gamma}{x_A^*}\frac{dx_A^*}{dI}
+\frac{\theta-\delta}{x_B^*}\frac{dx_B^*}{dI}
=0.
\end{aligned}
\]
Then we compute
\[
\frac{dx_B^*}{dI}
=
\frac{\gamma-\eta}
{\alpha(\theta-\delta)-\beta(\eta-\gamma)}
\frac{x_B^*}{I}.
\]
Since $x_B^*/I>0$ and $\alpha(\theta-\delta)-\beta(\eta-\gamma)\neq0$, infinitesimal homeostasis occurs if and only if $\gamma=\eta$. Moreover, the derivative vanishes for all $I>0$, so the homeostasis is perfect.

To establish GMAS rescue, we choose the kinetic complexes
\begin{equation}
\label{eq:gmas-four-complex-rescue-construction}
\widetilde{\boldsymbol{y}}_A=\alpha A+\beta B,
\qquad
\widetilde{\boldsymbol{y}}=\gamma A+\delta B,
\qquad
\widetilde{\boldsymbol{z}}=\gamma A+\theta B,
\end{equation}
where $\alpha>0$, $\theta\neq\delta$, and $\beta,\gamma,\delta,\theta\geq0$. These kinetic complexes satisfy $\gamma=\eta$ and $\alpha(\theta-\delta)-\beta(\eta-\gamma)=\alpha(\theta-\delta)\neq0$, so the kinetic deficiency is zero. The complex-balanced conditions \eqref{eq:gmas-four-complex-balance} give
\[
x_B^*(I) = \left(\frac{k_{yz}}{k_{zy}}\right)^{\frac{1}{\theta-\delta}}.
\]
Thus, the system exhibits perfect homeostasis for any choice of positive rate constants. Since this construction applies to every four-complex network, all seven failures under classical mass-action kinetics admit perfect GMAS rescue.
\end{proof}

\begin{remark}

\begin{enumerate}[label=(\roman*)]
\item For four-complex networks, the relevant direction is the reaction vector $\boldsymbol{z}-\boldsymbol{y}$ under classical mass-action kinetics (Lemma~\ref{lem:four-complex-criterion}), whereas under generalized mass-action kinetics, it is the kinetic reaction vector $\widetilde{\boldsymbol{z}}-\widetilde{\boldsymbol{y}}$ (Theorem~\ref{thm:gmas-four-complex-rescue}). In both settings, homeostasis occurs precisely when the corresponding vector is parallel to the $B$-axis.

\item The complex-balanced conditions for the two reversible pairs force $x_B^*(I)$ to be a power function of $I$. Consequently, its derivative can vanish only when $x_B^*(I)$ is constant, explaining why nontrivial infinitesimal homeostasis cannot occur in four-complex networks.
\end{enumerate}
\end{remark}

\section{Applications}
\label{sec:applications}

In this section, we apply the GMAS rescue results to three examples motivated by reaction mechanisms in pharmacokinetics and biochemical regulation. We consider reaction networks satisfying Assumption~\ref{assumption:network} and apply the graphical characterizations in Theorems~\ref{thm:gmas-three-complex-rescue} and~\ref{thm:gmas-four-complex-rescue}. In each example, GMAS rescue is achieved by modifying the kinetic orders, whereas infinitesimal homeostasis is impossible under classical mass-action kinetics.

\begin{example}[An open drug--metabolite system \cite{ChoYoon2018}]

Drug conversion and clearance are standard processes in pharmacokinetic modeling \cite{ChoYoon2018}. Motivated by these processes, we consider the following three-complex network:
\[
0\xrightarrow{I}A
\xrightarrow{k_{AB}}B
\xrightarrow{k_B}0
\]
where $A$ represents the parent drug and $B$ its metabolite. The reactions $0\to A$, $A\to B$, and $B\to0$ represent the supply of the parent drug, its conversion into the metabolite, and the clearance of the metabolite, respectively. Maintaining a stable metabolite concentration despite variations in drug supply may help preserve therapeutic efficacy and reduce the risk of toxicity.

Following the notation in \eqref{notation:nonzero_complex}, we have $\boldsymbol{y}_A=A$ and $\boldsymbol{y}_B=B$. Under classical mass-action kinetics, the steady-state output is $x_B^*(I)=I/k_B$, which is strictly increasing with $I$. Hence, infinitesimal homeostasis cannot occur.

To establish GMAS rescue, we choose the corresponding kinetic complexes $\widetilde{\boldsymbol{y}}_A=A$ and $\widetilde{\boldsymbol{y}}_B=A+B$. Following the notation in \eqref{notation:nonzero_complex_gmas}, we have $(\alpha,\beta,\gamma,\delta)=(1,0,1,1)$, so $\alpha\delta-\beta\gamma=1\neq0$ and the kinetic deficiency is zero. Since $\alpha=\gamma$, Theorem~\ref{thm:gmas-three-complex-rescue} guarantees perfect homeostasis. In particular, the complex-balanced conditions for the generalized mass-action system give
\[
x_B^*(I)=\frac{k_{AB}}{k_B},
\]
which is independent of $I$ for any choice of positive rate constants. Thus, the network admits perfect GMAS rescue.
\qed
\end{example}

\begin{example}[A drug--metabolite system with direct metabolite administration \cite{Kamath1981}]

We next consider an extension of the previous model motivated by pharmacokinetic studies of procainamide and its metabolite N-acetylprocainamide, including metabolite formation and direct administration \cite{Kamath1981}. We introduce an additional fixed supply of the metabolite and consider the following three-complex network:
\[
0\xrightarrow{I}A
\xrightarrow{k_{AB}}B
\xrightarrow{k_B}0
\qquad
0\xrightarrow{I_B}B
\]
where $I_B>0$ represents the additional metabolite supply through the reaction $0\to B$. 
With two pathways supplying the metabolite, maintaining a stable concentration as the parent-drug input $I$ varies is also an important regulatory objective.

Following the notation in \eqref{notation:nonzero_complex}, we have $\boldsymbol{y}_A=A$ and $\boldsymbol{y}_B=B$. Under classical mass-action kinetics, the steady-state output is $x_B^*(I)=(I+I_B)/k_B$, which is strictly increasing with $I$. Hence, infinitesimal homeostasis cannot occur.

To establish GMAS rescue, we choose the corresponding kinetic complexes $\widetilde{\boldsymbol{y}}_A=2A$ and $\widetilde{\boldsymbol{y}}_B=A+B$. Following the notation in \eqref{notation:nonzero_complex_gmas}, we have $(\alpha,\beta,\gamma,\delta)=(2,0,1,1)$, so $\alpha\delta-\beta\gamma=2\neq0$ and the kinetic deficiency is zero. Since $k_{BA}=0$ and $0<\gamma/\alpha<1$, Theorem~\ref{thm:gmas-three-complex-rescue} guarantees nontrivial infinitesimal homeostasis. In particular, the complex-balanced conditions for the generalized mass-action system give
\[
x_B^*(I)=\frac{I+I_B}{k_B\sqrt{I/k_{AB}}}
\quad \text{ with } \quad
\left.\frac{dx_B^*}{dI}\right|_{I=I_B}=0.
\]
Since $x_B^*(I)$ is not constant, the network admits nontrivial GMAS rescue at $I=I_B$ for any choice of positive rate constants.
\qed
\end{example}

\begin{example}[Protein dimerization]

Protein dimerization and oligomerization are widely studied mechanisms in biochemical regulation. In particular, activated Bax proteins form dimers that subsequently assemble into larger oligomeric structures during mitochondrial apoptosis \cite{Cui2008, Subburaj2015}. Motivated by these processes, we consider the following four-complex network:
\[
0\xrightleftharpoons[k_A]{I}A
\qquad
2A\xrightleftharpoons[k_{zy}]{k_{yz}}B
\]
where $A$ represents activated Bax monomers and $B$ represents their dimers. The reactions $0\rightleftarrows A$ and $2A\rightleftarrows B$ describe the supply and removal of activated monomers, and their reversible dimerization, respectively. Since Bax dimers contribute to larger oligomers involved in apoptosis, regulating their concentration despite variations in monomer supply is biologically important.

Following the notation in \eqref{notation:two_pair}, we have $\boldsymbol{y}_A=A$, $\boldsymbol{y}=2A$, and $\boldsymbol{z}=B$. Under classical mass-action kinetics, the steady-state output is $x_B^*(I)=\frac{k_{yz}}{k_{zy}}\left(\frac{I}{k_A}\right)^2$, which is strictly increasing with $I$. Hence, infinitesimal homeostasis cannot occur.

To establish GMAS rescue, we choose the corresponding kinetic complexes $\widetilde{\boldsymbol{y}}_A=A$, $\widetilde{\boldsymbol{y}}=2A$, and $\widetilde{\boldsymbol{z}}=2A+B$. Following the notation in \eqref{notation:four-complex-gmas}, we have $(\alpha,\beta,\gamma,\delta,\eta,\theta)=(1,0,2,0,2,1)$, so $\alpha(\theta-\delta)-\beta(\eta-\gamma)=1\neq0$ and the kinetic deficiency is zero. Since $\gamma=\eta$, Theorem~\ref{thm:gmas-four-complex-rescue} guarantees perfect homeostasis. In particular, the complex-balanced conditions for the generalized mass-action system give
\[
x_B^*(I)=\frac{k_{yz}}{k_{zy}},
\]
which is independent of $I$ for any choice of positive rate constants. Thus, the network admits perfect GMAS rescue.
\qed
\end{example}

\section{Discussion}
\label{sec:discussion}

In this paper, we studied GMAS rescue in 88 two-species binary reaction networks that are weakly reversible and deficiency zero, among which $63$ cannot exhibit infinitesimal homeostasis under classical mass-action kinetics. Remarkably, all $63$ failures admit GMAS rescue with kinetic deficiency zero, including $38$ perfect rescues and $25$ nontrivial rescues. This shows that the additional freedom in generalized kinetic orders can overcome restrictions imposed by classical mass-action kinetics.

A key contribution of this work is the graphical characterization of GMAS rescue. For three-complex networks, the presence or absence of the two incoming reactions to the output complex determines whether perfect or nontrivial infinitesimal homeostasis can occur. For four-complex networks, the direction of the kinetic reaction vector determines the existence of perfect homeostasis. Moreover, GMAS rescue is possible for any choice of positive rate constants, although the kinetic orders required for rescue may depend on these constants. These results reveal how network structure and kinetic orders jointly determine the existence and type of infinitesimal homeostasis.

One direction for future work is to identify general necessary and sufficient graphical conditions for GMAS rescue beyond the networks considered here. This includes investigating networks with more species or higher molecularity, where interactions among multiple reaction pathways may lead to more complex homeostasis mechanisms. Extending the analysis to networks with positive deficiency or conservation laws presents further challenges, since the existence, uniqueness, and parametrization of positive steady states may require additional tools. Furthermore, generalized mass-action systems with multiple inputs and outputs may exhibit richer homeostasis patterns beyond those considered here. Another question is whether GMAS rescue can be achieved with kinetic orders independent of the rate constants, providing a stronger form of robustness. Studying these questions may lead to a general structural theory of GMAS rescue in reaction networks.

\section{Statement on AI use}

ChatGPT was used to check the proofs in the paper and to polish the language. The authors take full responsibility of the results in the paper.


\bibliographystyle{plain}
\bibliography{references}

\end{document}